\documentclass[conference]{IEEEtran}
\usepackage[T1]{fontenc}
\usepackage{cite}
\usepackage{amsmath}
\usepackage{booktabs}
\usepackage[hyphens]{url}
\usepackage{balance}
\usepackage{tikz}
\usetikzlibrary{arrows.meta,calc}

\begin{document}

\title{Executable Financial Reasoning\\in the FinReason Cup: Program Induction\\and Rule-Based Audit Verification}

\author{\IEEEauthorblockN{Aditi Patodiya}
\IEEEauthorblockA{Independent Researcher \\
Team Patodiya Research, FinReason Cup}}

\maketitle
\begin{tikzpicture}[remember picture,overlay]
\node[anchor=south,align=justify,text width=\textwidth,font=\footnotesize,inner sep=0pt]
at ([yshift=0.30in]current page.south) {\copyright\ 2026 IEEE. Personal use of this
material is permitted. Permission from IEEE must be obtained for all other uses, in any current
or future media, including reprinting/republishing this material for advertising or promotional
purposes, creating new collective works, for resale or redistribution to servers or lists, or
reuse of any copyrighted component of this work in other works. Accepted version of a
paper at the 2026 IEEE International Conference on Big Data (IEEE BigData 2026).};
\end{tikzpicture}

\begin{abstract}
Template-generated reasoning benchmarks can state in each question the
calculation it expects. We present an
executable-reasoning pipeline for such benchmarks that calls no language
model at prediction time. It identifies each question's template from its
number-masked text, induces an exact-arithmetic program from the released
solved instances, ships only components that reproduce every released gold
value, and checks components on unlabelled draws against reference programs
for the stated calculation. Unreleased templates receive programs
transcribed with AI assistance and reviewed by the author, and audit cases
built on public data-quality rules are answered by executing those rules. In
the FinReason Cup at IEEE BigData 2026, the pipeline matches every final
answer and reasoning step of the in-sample practice split and 580 leaderboard cases whose gold is withheld, and official Task~1 test scoring ranks it fourth of 27, tied for the most correct final answers. Its XBRL rule engine
scores 96.62\% on the Task~3 test set under the official judge, ranking fifth
of 23.
The stated-calculation
check also exposes a limit of program induction: exact agreement with released instances
can conceal a formula that contradicts the stated calculation. The check identified 38 of 290
templates whose selected formula fit a coincidence that held in the released
instances but not in evaluation draws; a separate
held-out rebuild missed 76 of its own 86 coincidence-fitted components. Benchmarks that
release solved instances should sample them as freely as their evaluation
draws and publish a recovery baseline.
\end{abstract}

\begin{IEEEkeywords}
financial reasoning, program induction, benchmark design, exact arithmetic,
XBRL
\end{IEEEkeywords}

\section{Introduction}

Many reasoning benchmarks are generated from parametric
templates~\cite{xie-etal-2026-finchain,mirzadeh2024,srivastava2024functional}: a
program draws numbers, writes the question, and computes the gold answer and
its intermediate steps. Task~1 of the FinReason
Cup~\cite{finreason2026overview,finreason2026task1overview} asks entrants to
answer financial word problems generated this way from 290 public templates,
which descend from the FinChain benchmark, and from further templates that are
never released; its questions describe in words the calculation they expect.
Scoring is strict: the
final answer must match after canonical rounding, and each intermediate
``trace slot'' must match under exact rational arithmetic. The evaluation set
splits into a seen stratum, whose template structures appear in the
released training data, and a hidden stratum of structures no released
instance shares.

We present an executable-reasoning pipeline for such benchmarks whose
prediction path never calls a language model (Fig.~\ref{fig:pipeline}).
It identifies the template behind a question by masking out the numbers and
matching the remaining text shape, then applies a small arithmetic program,
induced once per template over the solved instances the benchmark releases,
eleven per template here, and evaluated in exact fractions over the question's
own numbers. A gate replays every induced component (the program for one final
answer or one trace slot) against all of its gold
instances and ships nothing that fails, and a stated-recipe check compares
shipped components on unlabelled draws with reference programs for the
calculation each question states. Apart from the scorer's serialisation
contract and a few templates' generator source, induction needs only
maskable question text and solved instances; the check, its replacements and the
hidden-template programs also need questions that state their calculation. On the 290-case public practice split,
which is in-sample by construction, the pipeline matches all 290 final answers
and all 518 trace slots under the organizers' scorer. On the cup's
development leaderboard, 580 other draws of the same templates with gold
withheld, it matches all 580 final answers and all 1,036 trace slots. Official test scoring ranks it fourth of 27, tied at 0.9992 for the top
final-answer score.

Perfect scores on draws like the labelled ones leave one question open: what does passing the
eleven-instance gate establish? The answer can be measured without any test
labels. On 101 of
the 290 templates the released instances share a parameter value or a
relation between parameters that the unlabelled evaluation draws break.
On 38 templates, most of them among those 101, the search selected a formula
that fits the labelled draws only through a coincidence. The usual control, a rebuild that withholds the scored instance,
misses 76 of the 86 such components in its own build, because the withheld
instance is one more draw from the same correlated sampler.

A perfect score from a solver that reuses programs built once per template
also measures the seen split, as degenerate baselines do in the
annotation-artifact
literature~\cite{poliak2018,gururangan2018,patel2021,balepur2024}. Because the taxonomy is public and the cup releases
fully solved instances, the seen stratum admits closed-form recovery, checked
component by component against the released gold values. Program search over
solved examples is established competition
practice~\cite{icecuber2020,nemotron2026,nvidia2026}; the cup's unlabelled
evaluation draws measure what agreement with those examples can miss.

The cup's hidden stratum, which holds structures no released instance
shares, carries half the primary metric and the first tiebreaker, and our recovery
does not reach it: the shape matcher leaves 348 test cases unmatched, the
stratum's size (Section~\ref{sec:stratum}). Instead, the entry answers each hidden case with a program transcribed, with
AI assistance and the author's review, from the calculation its question
states (Section~\ref{sec:hidden}). The whole entry is
program-of-thought reasoning compiled per template: as in Program of
Thoughts~\cite{chen2023pot} and PAL~\cite{gao2023pal}, each answer is computed
by executing a program rather than generated as text, but each program is
built once per template ahead of time and reused on every draw. The reasoning
behind every answer can therefore be ``executed, checked, and reproduced'', as
the cup's central question asks. In Task~3, whose cases are each built around
a finding of a published data-quality rule, the same idea gives a reference
system for audit verification: our entry executes the checks those rules
define (Section~\ref{sec:task3}).

The contributions:
\begin{itemize}
\item An executable-reasoning pipeline for template-generated problems that
answers every case by executing a program, with no language-model call at
prediction time, instantiated for Task~1:
rational-aware shape identification with zero conflicting keys, a five-stage
exact program build whose search alone validates 283 of 290 template finals, a
serialisation and answer policy derived from the scorer's own code, and
AI-assisted, author-reviewed programs for the 116 hidden templates. Every score comes from
the organizers' unmodified tooling, whose published baseline figures our harness reproduces to the last digit (Sections~\ref{sec:system}
and~\ref{sec:results}).
\item A measured limit of program induction from solved examples, and the
check that catches it. When the released instances share a coincidence that
evaluation draws break, exact agreement can pass a formula that contradicts
the stated calculation: the search did so on 38 of the 290 Task~1 templates,
including 18 of the 58 advanced ones, which put
53 final answers contradicting the stated recipe into an earlier test archive
that passed the official checks.
A held-out rebuild misses 76 of
its 86 such components; agreement with each question's stated recipe on
the unlabelled draws is how the 38 were found
(Sections~\ref{sec:degeneracy} and~\ref{sec:boundary}).
\item An independent check of the stratum split: the shape matcher assigns a
recovered template to 580 of the 928 test cases and none to the other 348, the
counts the scorer freezes for the two strata, and no unmatched question shape
reaches 0.21 similarity to a labelled one (Section~\ref{sec:stratum}).
\item Rule execution as a reference system for audit verification: a Task~3
engine, also free of model calls, that runs selected mechanisms of the public XBRL US data-quality rules on each filing
(Section~\ref{sec:task3}). It scores 96.62\% on the test set under the organizers' official judge,
ranking fifth of 23.
\end{itemize}

\section{Task~1 and Scoring}
\label{sec:task}

The Task~1 corpus is generated from 290 templates: 12 domains, 58
topics, and per topic two basic, two intermediate, and one advanced template.
The cup releases 2,900 training cases (ten per template) and a 290-case public
practice split (one per template, the release's \texttt{dev\_*} files), each
carrying the gold final answer and the gold value of every trace slot. Two
evaluation sets have no released gold: a 580-case leaderboard set and a
928-case test set, which the scorer freezes as 580 seen-stratum and 348
hidden-stratum cases, the hidden ones drawn from template structures absent
from every released split. Answers are decimals with a specified rounding contract
or enums such as risk bands, and cases carry up to three trace slots.

Scoring is exact. A final answer counts only if it equals the gold value
after half-up rounding to the specified places; a slot counts only under
exact rational equality, with non-terminating values written as irreducible
fractions. Case scores aggregate hierarchically, template to difficulty cell
to topic to domain to stratum. The scorer fixes the difficulty weights at
2/5, 2/5 and 1/5 for basic, intermediate and advanced on the seen stratum,
and at 1/2 each for intermediate and advanced on the hidden stratum, which
holds no basic cases. The combined score averages the two strata. Ranking uses the tuple
(combined final-answer, hidden final-answer, combined step score), so the
hidden stratum carries half the primary metric and all of the first
tiebreaker. The cup's development leaderboard evaluates uploads on the
580-case leaderboard set and ranks them beside three organizer model
baselines~\cite{finreason2026task1overview}, named Lite, Standard and
Advanced, with a rule-based reference,
Financial Rules, reported in its score notes.

\section{System}
\label{sec:system}

\begin{figure}[t]
\centering
\scriptsize
\begin{tikzpicture}[
  box/.style={draw, rounded corners=1pt, align=center, inner sep=1.8pt,
    minimum height=4.4mm},
  bld/.style={box, dashed},
  ar/.style={-{Stealth[length=1.3mm]}},
  dar/.style={ar, dashed},
  lab/.style={font=\scriptsize, inner sep=1pt}]
\node[box] (q) at (1.1,0) {Task~1 question text};
\node[box] (sh) at (1.1,-0.56) {mask numbers, look up shape};
\node[box] (tp) at (-0.15,-1.55) {template program\\(search, generator\\form, stated recipe)};
\node[box] (hp) at (2.55,-1.55) {hidden-template\\program (AI-transcribed,\\author-reviewed)};
\node[bld] (si) at (-2.95,-1.05) {11 solved\\instances:\\search, gate};
\node[bld] (ud) at (-2.95,-2.05) {unlabelled draws:\\recipe check};
\node[box] (ev) at (1.2,-2.42) {exact rational evaluation};
\node[box] (se) at (1.2,-2.92) {serialise to the scorer's contract};
\node[box] (t3i) at (-2.75,-3.58) {Task~3 filing\\and query};
\node[box] (t3r) at (0.2,-3.58) {DQC 0015, 0117, 0126\\checks, exact decimals};
\node[box] (t3o) at (2.85,-3.58) {reported and\\implied values};
\draw[ar] (q) -- (sh);
\coordinate (j) at ($(sh.south)+(0,-0.25)$);
\draw (sh.south) -- (j);
\draw[ar] (j) -| node[lab, pos=0.3, above]{match} (tp.north);
\draw[ar] (j) -| node[lab, pos=0.3, above]{no match} (hp.north);
\draw[dar] (si.east) -- ($(tp.west)+(0,0.1)$);
\draw[dar] (ud.east) -- ($(tp.west)+(0,-0.1)$);
\draw[ar] (tp.south) |- (ev.west);
\draw[ar] (hp.south) |- (ev.east);
\draw[ar] (ev) -- (se);
\draw[ar] (t3i) -- (t3r);
\draw[ar] (t3r) -- (t3o);
\end{tikzpicture}
\caption{The pipeline. Solid: the prediction path, which calls no model.
Dashed: build time; the recipe check picks where stated recipes replace
searched components. Top: Task~1. Bottom: Task~3.}
\label{fig:pipeline}
\end{figure}
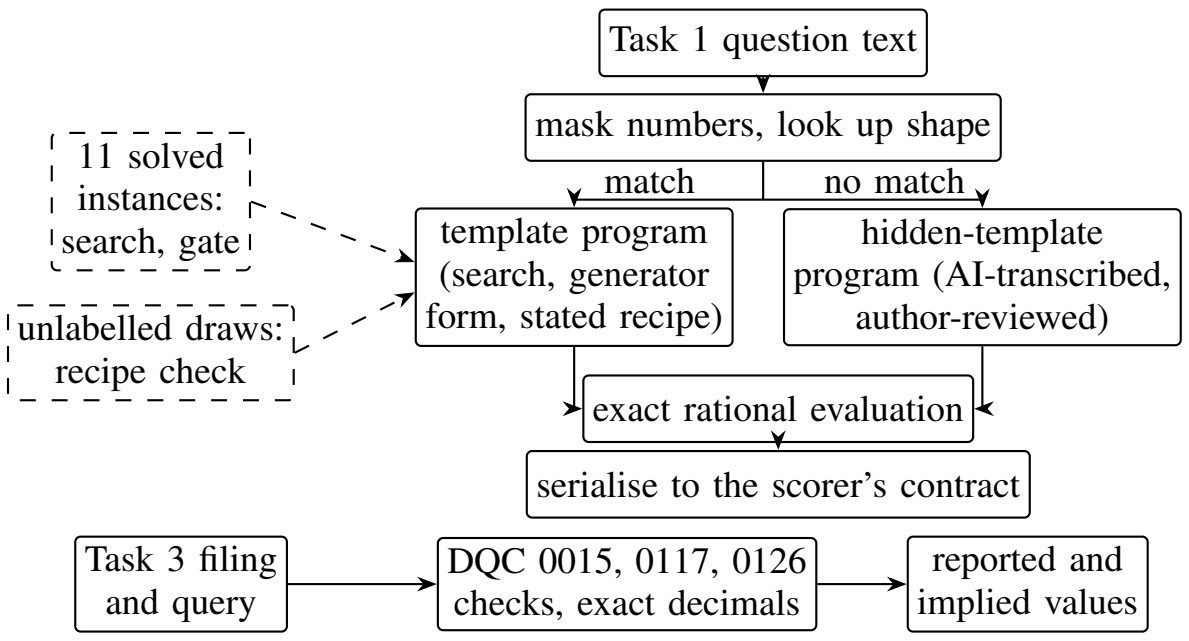

The pipeline has three parts: identify the template, run its induced
program, serialise legally (Fig.~\ref{fig:pipeline}). Everything downstream of the question text is
exact rational arithmetic in the Python standard library, and the build has
no randomness to seed.

\subsection{Template Identification by Number-Masked Shapes}
\label{sec:shapes}

Once numbers are masked out, template identification reduces to string
lookup. Every number in the question body is replaced by a placeholder
token and whitespace is collapsed; the resulting shape is the key into an
index built from the 3,190 gold-labelled cases. The index has 321 exact
keys, and no key maps to two templates. Lookup tries three tiers in order:
exact shape, a relaxed key (case-folded, de-pluralised,
punctuation-stripped), then a fuzzy match at similarity ratio above 0.93. On
every case with a published template label the recovered
identity agrees with the manifest. The relaxed tier
never fires, and four cases, two per evaluation split, go through the fuzzy
one at similarity above 0.95 (Section~\ref{sec:stratum}).

The number tokeniser treats rationals as single tokens. Some questions embed
literal fractions such as $-3/17$;
a naive number regex splits them in two, which destabilises the parameter
count of twelve templates across their own instances and fragments the shape
index to 457 keys, with 572 and 560 exact matches among the 580 seen cases
of the leaderboard and test sets. The rational-aware tokeniser removes every
unstable template, needs 321 keys and lifts exact matching on both sets to
578, with the remainder caught by the fuzzy tier.

\subsection{Solver Induction from Eleven Instances}
\label{sec:induction}

Search over the released instances does most of the work. It validates
283 of the 290 template finals and 513 of the 518 slot definitions. The seven
finals it does not reach are written from the public FinChain generator
functions. A further 72 components across 36 templates are replaced by the
recipe the question itself states, for the reason
Section~\ref{sec:degeneracy} gives. Table~\ref{tab:stages} counts the
templates, components and test cases of each method. Per template the search:

\begin{enumerate}
\item lifts the ordered numbers out of the question body as parameters
$p_0..p_k$, appending literal true/false tokens as 1/0, which nine templates
carry;
\item enumerates expressions bottom-up over $+$, $-$, $\times$, $\div$,
min/max, $1 \pm x$ growth shifts, clamps at zero, and integer or
parameter-valued powers, keyed by the expression's value vector across all
eleven instances, so observationally equivalent expressions collapse to one
pool entry;
\item inverts the target through one more operator when the pool lacks it; a
half-up rounded target is known only to a half-ulp interval, so the operand
is found by binary search over the sorted pool and verified exactly;
\item solves trace slots in order, feeding each solved slot back as a leaf
for later slots and the final answer, which mirrors how the generators build
a reasoning chain and reaches deep expressions cheaply;
\item keeps the smallest expression that reproduces every gold value.
\end{enumerate}

Enum answers are induced as decision lists: each round finds one expression
whose sign exactly separates one remaining label, or, failing that, a
disjunction or conjunction of two sign tests, as the questions word their
rules, found on a sign-mask index of the pool. A validated
boolean slot threads its truth value forward as an ordinary 1/0 leaf for
later arithmetic. Enum outputs appear in 21 of the 290 templates, and every
one of them validates.

The search escalates through three stages, each spent only on templates the
previous stage left open. Stage~1, the cheap pool, validates 237 of 290
finals. Stage~2 adds one multiplicative level over the question's own
quantities (the shape of weighted averages and discounted sums) and reaches
260. Stage~3 adds target transforms (solve $T \cdot D$ for a question
quantity $D$, divide back), three- and four-term sum-of-products peeling,
geometric sums, derived exponents such as $(1+r/(100m))^{mn}$, and piecewise
conditionals, and reaches 283. Each call to the solver carries a fixed
ceiling on candidate combinations in place of a wall-clock cutoff: the same
inputs always explore the same candidates in the same order, and the build
reproduces every program exactly. Four know-your-customer templates whose deciding
variable is a word are handled by a text-rule parser that, at prediction time,
reads the mapping table each question states, so its output follows the
table a draw states rather than one fitted to the labelled draws; it passes
the same gate. Figure~\ref{fig:solvers}
shows two recovered programs. The second is the weighted average cost of
capital with preferred stock, $(E k_e + P k_p + D k_d^{at})/(E+P+D)$, found by
sum peeling in a rearranged form a transcriber would not write.

Two further stages place 96 of the 808 shipped components. Stage~4 supplies the seven
generator forms. Stage~5 then applies the stated recipes on the templates
Section~\ref{sec:degeneracy} identifies, overriding components that already
cleared the gate. Every stage-5 replacement passes the same eleven-instance
gate before it ships; a replacement that fails leaves the incumbent in place,
and running the stage twice changes nothing. Each shipped template records its last stage, and the stage rows of
Table~\ref{tab:stages} are read off the artifact.

\begin{table}[t]
\caption{Construction methods. Templates and test cases are counted by the
last stage that placed a component; finals are cumulative. Components (comp.)
are counted by the stage that placed them, searched ones at their template's
last search stage, stage~1 including seven from the text-rule parser. Every seen method matches all of its practice and leaderboard values;
official totals give accuracy per stratum only: 579 of 580 seen and all 348
hidden test finals.}
\label{tab:stages}
\centering
\footnotesize
\setlength{\tabcolsep}{3pt}
\begin{tabular}{llcccc}
\toprule
stage & what it adds & templates & finals & comp. & cases \\
\midrule
1 & pairwise pool, one inversion & 208 & 237 & 569 & 416 \\
2 & one multiplicative level & 19 & 260 & 67 & 38 \\
3 & transforms, peeling, piecewise & 20 & 283 & 76 & 40 \\
4 & generator forms & 7 & 290 & 24 & 14 \\
5 & stated recipes & 36 & 290 & 72 & 72 \\
\midrule
-- & hidden-template programs & 116 & -- & -- & 348 \\
\bottomrule
\end{tabular}
\end{table}

\begin{figure}[t]
\footnotesize
\begin{verbatim}
green_bonds.compound_yield.basic
 trace_1 = (1 + p3/100) ** p6
 trace_2 = p0 * trace_1
 final   = trace_2 - p0
corporate_finance.wacc.preferred_capm_wacc
  .intermediate
 trace_1 = p4 + (p5 - p4) * p3
 trace_2 = p1 / ((p0 + p1) + p2)
 trace_3 = (1 - p8/p10) * p7
 final   = ((p0*trace_1 + p1*p6)
            + p2*trace_3) / ((p0 + p2) + p1)
\end{verbatim}
\caption{Two induced solvers from the shipped artifact, with slot names
shortened and redundant parentheses dropped. $p_N$ is the $N$th number in the
question, and each slot feeds later expressions.}
\label{fig:solvers}
\end{figure}

\subsection{Eleven-Instance Gate, Serialisation, Answer Policy}
\label{sec:gate}

Only components matching every released gold value pass the gate. Every
component is replayed against all eleven gold instances: a slot is emitted at
prediction time only if it reproduced all eleven gold slot values under exact
rational equality, and a final answer only if it reproduced all eleven gold
answers under the scorer's own canonicalisation. The gate is per component, so a template
whose final could not be derived still contributes its validated slots.

Serialisation follows the submission contract exactly: terminating values as
finite decimals, non-terminating values as irreducible fractions, a value
terminating when its reduced denominator has no prime factor other than 2 and
5. Writing a
terminating value as a fraction is a validation error that rejects the whole
submission rather than costing one wrong answer, and 9.6\% of the labelled
corpus's gold slot values are non-terminating.

The answer policy is read off the scorer's code, in which a null and a wrong
value are scored identically, so abstention has no accuracy value and the
only hazard is an illegal serialisation. Every case of every shipped
prediction file carries a final answer. For cases no template matches, the
build also fits a fallback guess on the labelled corpus, which earlier test
archives used and the programs of Section~\ref{sec:hidden} replace in the
ranked one.

Compliance: the pipeline uses the cup's released data (CC BY 4.0) and the
public FinChain generator source (Apache-2.0) at commit 146eaa8, the version
the cup's provenance notice pins. Questions are matched to the cup's labelled
templates by the shape lookup of Section~\ref{sec:shapes}, not to FinChain
code. FinChain functions were read, never executed, and rewritten as
exact-fraction programs: for the seven stage-4 templates they supply the generator forms
(Table~\ref{tab:stages}), and for
eleven templates, those seven included, they supply the reference forms of
Section~\ref{sec:degeneracy}. That source also served to sanity-check induced
formulas, and no FinChain output was used as an oracle. Neither the pipeline
nor the hidden-stratum programs use the network at run time, and the
pipeline invokes the organizers' unmodified scoring, validation, and
packaging code as a subprocess for every reported score. The unlabelled
leaderboard and test questions were used to select which search-fitted
components stage~5 replaces (Section~\ref{sec:degeneracy}), and every induced
component is validated solely against the cup's own gold files.

\subsection{Hidden-Stratum Programs}
\label{sec:hidden}

The shape matcher leaves 348 test cases unmatched
(Section~\ref{sec:stratum}), and none of our induced programs fires on them. The ranked entry answers all 348 cases, every
final answer and all 456 trace slots, with one program per hidden template,
its output rounded and serialised under the same contract as the induced
programs. For the 116 hidden templates, the author directed the work
throughout: an AI assistant transcribed each question's stated calculation
into a small deterministic program, and the author reviewed every program
before submission, revising those her review questioned. Each program was
also checked by two independent model readings, an adjudication step and a blind
audit. The prediction path itself calls no model.

The two readings, by different models, were each written and run before the
other was seen; an adjudicator settled disagreements from the question text,
and the audit re-derived each template from its text before seeing a program's
output.

The first reading ran on Claude Opus~5.5, prompted to implement each recipe
literally, clause by clause; the second ran on Claude Sonnet~5, prompted to
restate the recipe as numbered symbolic steps first. All other agents ran on Claude Opus~5.5. The workflow scripts set no sampling
parameters, and the prompts and the readers' brief, with its rules and a
worked example, ship with the code.
The adjudicator, who re-read all 116, confirmed the agreed reading on 107 and
settled the other 9, and blind audits covered all 116. The five recorded workflows (the transcription build, two further audits, a blind re-solve of all 116 and a referee panel on four contested templates) used 108 agents, 125 minutes of wall clock and 9.7 million tokens, 6.0 million of them in the 64-minute build; an earlier pilot is not counted. The author reviewed all 116 programs on a
review sheet and approved each later change. A new hidden template
thus costs one program, 30 lines at the median, and its share of that build
and review. For a seen template the search took a median of 11~s, 42 minutes at the
longest, and the check needs one reference form; a clean rebuild of all 290
took 2~h 14~min, and predicting all 928 test cases takes about two seconds on a laptop.

\section{Results}
\label{sec:results}

\subsection{Scorer Fidelity and the Practice Split}

Our harness measures what the organizers' scorer measures. We ran the cup's
own baseline commands, \texttt{baseline-b0} (no answer) and
\texttt{baseline-b1} (rule-based), through the same scorer, and both reproduce
to the last digit the practice-split figures the cup published for them. On the
290-case practice split the pipeline matches 290 of 290 final answers and 518
of 518 trace slots (Table~\ref{tab:headline}). That perfect score is the
in-sample ceiling the gate guarantees, since the practice instance is one of
the eleven that every shipped component reproduces.

On the development leaderboard's 580 cases, whose gold is withheld, the entry
scores 1.0000 on final answers and on reasoning steps, matching all 580 finals
and all 1,036 slots, against 0.9844 and 0.9900 for the strongest organizer
baseline (Table~\ref{tab:headline}). Because the upload is the entry's first on that board, no board score or gold
value informed any solver; the unlabelled leaderboard questions did inform
which components stage~5 replaces (Section~\ref{sec:gate}). Those draws expose
5 of the 38 coincidences (Section~\ref{sec:degeneracy}), in five finals and
five slots where the search's choice differs from the stated recipe, and the
perfect score shows the gold agreeing with the recipe on all ten. The cup released Task~1 test scores on 28~October: the entry scores 1.0000 on
hidden final answers, 0.9992 on combined ones and 0.9954 on combined steps,
with 927 of 928 finals correct, a count no entry exceeds, and ranks fourth of
27 teams (Section~\ref{sec:ranking}).

\begin{table}[t]
\caption{Seen-template scores on two case sets under the organizers' scorer.
Top: the labelled practice split, with B1 (five-rule) and B0 (no-answer)
rerun with the cup's baseline commands. Bottom: our upload and the organizers'
baseline rows on the development leaderboard's 580 cases, whose gold is
withheld.}
\label{tab:headline}
\centering
\footnotesize
\setlength{\tabcolsep}{4pt}
\begin{tabular}{lcccc}
\toprule
entry & final answer & step score & finals & slots \\
\midrule
\multicolumn{5}{l}{\emph{practice split, 290 labelled cases (ours in-sample)}} \\
ours & \textbf{1.0000} & \textbf{1.0000} & 290/290 & 518/518 \\
B1 & 0.0208 & 0.0116 & 5/290 & 4/518 \\
B0 & 0.0000 & 0.0000 & 0/290 & 0/518 \\
\midrule
\multicolumn{5}{l}{\emph{development leaderboard, 580 other cases, gold withheld}} \\
ours & \textbf{1.0000} & \textbf{1.0000} & 580/580 & 1,036/1,036 \\
Advanced & 0.9844 & 0.9900 & -- & -- \\
Standard & 0.9806 & 0.9877 & -- & -- \\
Lite & 0.2340 & 0.5554 & -- & -- \\
Financial Rules & 0.0208 & 0.0116 & -- & -- \\
\bottomrule
\end{tabular}
\end{table}

\subsection{Search Coverage}

A template counts as fully validated only if its final and every slot
reproduce all eleven gold instances, and all 290 do, at every difficulty
level. Search misses seven
finals, four advanced and three intermediate, none basic, where the induced
expressions run deepest, such as discounted cash flows that add a Gordon
terminal value.

\subsection{When Eleven Instances Agree Too Well}
\label{sec:degeneracy}

Exact agreement with released solved instances can conceal a recovered
formula that contradicts the question's stated recipe, and on 38 of this
benchmark's 290 templates it did. The gate's
evidence is a system of equations: eleven instances give eleven constraints on
the unknown program, and only a draw where two parameters differ separates a
program that reads one of them from a program that reads the other. If the
sampler behind the released instances holds the two parameters in a fixed
relation on every one of the eleven, no constraint separates the programs, and
the search returns whichever is smaller under its own ordering. Both programs
pass the gate.

A scan of the released parameter columns finds an exact relation on
204 of the 290 templates; most of these relations are literal constants the
template text itself fixes, such as 100, 12 or 365. On 87 templates the relation ties two or
three parameters together instead of pinning one. On 101 templates some
unlabelled draw breaks the relation, and those are the ones that matter here.
The relations broken there are 258 affine pairs, 42 constants, 30 fixed
ratios, 12 fixed differences and 2 additive triples.

The breaks concentrate on the test draws: 676 there against
62 across the leaderboard draws, 101 templates against 14, so the leaderboard
draws largely preserve what breaks on the test draws. Train, practice and
leaderboard behave like draws from one sampler, and the seen test draws behave
like draws from another. A quick-ratio template illustrates the pattern. All eleven
labelled draws set current assets at exactly twice current liabilities, in
round thousands such as 64,000 over 32,000 and 88,000 over 44,000, while the
two test draws are 44,676 over 22,593 and 59,200 over 28,145. Some test draws
also cross constraints the question text states, one disclosing a twelve-year
savings horizon beside wording that fixes the horizon at three, four or five
years, and another counting 375 days where the same question allows an integer
from 1 through 365.

The 5~September search selected a coincidence-fitted formula on 38 of the 290
templates, in 82 components. Each was checked against the question's own text
on a draw that exposes it: a
three-for-one share split where the program had hard-wired a doubling, an
option return that multiplied by a strike fixed at 100 in every labelled draw,
four synergy lines in arithmetic progression. In the share-split case, every
labelled instance of the earnings-per-share template splits
two for one, so a program that doubles the beginning share count reproduces
all eleven gold values, while the question text says to multiply beginning
shares by the split factor. On the leaderboard draw with 600,000 beginning
shares and a factor of 3, the searched program returned 1,200,000 adjusted
shares and earnings per share of 5.79, where the stated recipe gives 1,800,000
and 3.86. Figure~\ref{fig:coincidence} puts the two programs side by side.

\begin{figure}[t]
\footnotesize
\begin{verbatim}
corporate_finance.eps.eps_pref_div_split
  _weighted.advanced
 selected by the search
  trace_1 = p1 * (p2 * 4)
  trace_2 = p3 + p3
  final   = (p0 - trace_1) / trace_2
 recipe the question states
  trace_1 = (p1 * p2) * 4
  trace_2 = p3 * p4
  final   = (p0 - trace_1) / trace_2
\end{verbatim}
\caption{Two programs for one template, both reproducing all eleven labelled
instances. $p_3$ is the beginning share count and $p_4$ the split factor, 2 on
every labelled draw, so \texttt{p3 + p3} and \texttt{p3 * p4} agree there and
differ wherever $p_4 \neq 2$. The two \texttt{trace\_1} forms are one product,
differently associated.}
\label{fig:coincidence}
\end{figure}

A rebuild that withholds the practice instance detects few of them, and the
reason it fails shows why our check uses the unlabelled draws. We rebuilt
the search of 5 September, stages 1 to 3, from the 2,900 training
cases alone, shape index included, holding template identification out as
well, and scored it on the 290 practice cases.
Table~\ref{tab:holdout} sets it beside the same search fitted on all eleven
instances; only the right-hand column holds the practice split out. By the
usual reading of such a control, the comparison is reassuring: the
final-answer score falls by 0.013 and the step score by 0.009, and template
identification still reaches all 290 cases, 289 of them by exact shape and one
by the fuzzy tier.

The gaps are small because the withheld instance is one more draw from the
correlated pool, so it exposes only the coincidences that this one draw
happens to break. The held-out build carries 86 coincidence-fitted components
of its own, and 76 of them reproduce the withheld instance
exactly, leaving 10 that it catches.

\begin{table}[t]
\caption{Held-out rebuild beside the in-sample build, both the 5~September
search (stages 1 to 3; the current search reaches 283 finals,
Table~\ref{tab:stages}). Left: fitted on all eleven instances, practice
included (in-sample). Right: fitted on the ten training instances (practice
held out). Validated counts use each build's own instances; scores come from
the organizers' scorer on the practice split.}
\label{tab:holdout}
\centering
\footnotesize
\setlength{\tabcolsep}{3pt}
\begin{tabular}{lcc}
\toprule
measurement & fitted on 11 & fitted on 10 \\
\midrule
templates fully validated & 279/290 & 280/290 \\
practice final-answer score & 0.9626 & 0.9493 \\
practice step score & 0.9906 & 0.9820 \\
practice finals matched & 279/290 & 275/290 \\
practice slots matched & 511/518 & 505/518 \\
coincidence-fitted components & 82 & 86 \\
of those, reproduced by the practice draw & 82 & 76 \\
\bottomrule
\end{tabular}
\end{table}

What does find them is agreement with the recipe each question states. We
wrote a reference form, the stated recipe as a program, for each of the 806
shipped components whose template carries a numeric quantity, which 289 of the
290 templates do. Each form was read from the question text or, for eleven
templates, from the published generator functions, and passed the same
eleven-instance gate. Every component the search shipped was compared with its
reference on all 1,160 unlabelled seen-stratum draws, and the comparison first
flagged 39 templates, 38 of them confirmed on a draw that exposes the
coincidence, against 29 for the relation scan alone
(Table~\ref{tab:degeneracy}). Nine of the 38 never surface in the
parameter columns at all. Four are rounding coincidences, where
a price rounds to 0.00 on every labelled draw, or half-up rounding absorbs an
extra term, or a branch switches only on a one-cent edge. Two are threshold or
range coincidences inside a decision rule, two are numeric proxies for a word
or a flag that happens to track a score, and one is a nonlinear identity of
the labelled draws. A substitution test puts each relation into the program
and asks whether the emitted value moves. It reaches 27 of the 38, which is
the scan's 29 less the two templates where a literal stands in for a relation.

The relation scan is a screen and not a verdict: 72 of the 101 templates it
flags carry a correct program, so each flag still needs a reading of the
question. Where both programs clear the gate, the reference wins, because the
gate cannot rank two programs that both clear it; 72 components in 36
templates were replaced and the other two templates take their generator form.
After the replacement no shipped component with a reference form disagrees with it on
any of the 1,160 draws. This is agreement with our reading of the
questions rather than a score: a reading error that coincided with the
search's error on every unlabelled draw would be invisible to it. A reading
error on its own does get caught: one of the first 39 flags was our own, a
reference that capped a supply-chain net present value at five years where a
test draw discloses a twelve-year horizon, and its correction turned 39 flags
into 38. Each flag was settled by working an exposing draw from the question
text, and the worked values of ten templates are pinned as tests in the
released code, beside the reference forms.

The size of the effect shows in a submitted file.
An earlier test archive, which passed the official checks, carried
53 final answers, for 9.1\% of the 580 seen-stratum cases, and 78 trace slots
from coincidence-fitted components that disagree with the reference forms, in
36 of the 38 templates. In the ranked archive, whose seen records are those of
that archive's corrected version, every seen-stratum value with a reference form matches it, 1,612 in all: 578
of the 580 final answers and their 1,034 slots. The official totals imply that
gold agrees with the reference forms on at least 52 of those 53 finals.

\begin{table}[t]
\caption{Coincidences that passed the eleven-instance gate: counts from the recipe
check against reference forms, not organizer scores. The 38 are
the templates the stated-recipe check finds.}
\label{tab:degeneracy}
\centering
\footnotesize
\setlength{\tabcolsep}{3pt}
\begin{tabular}{lc}
\toprule
measurement & value \\
\midrule
templates with a relation an evaluation draw breaks & 101/290 \\
relation breaks, test draws vs.\ leaderboard draws & 676 vs.\ 62 \\
templates where the search fitted a coincidence & 38 \\
components in them & 82 \\
of those templates, found by the relation scan & 29 \\
found by substituting the relation into the program & 27 \\
confirmed by agreement with the stated recipe & 38 \\
components disagreeing after replacement & 0/806 \\
\bottomrule
\end{tabular}
\end{table}

\subsection{The Stratum Boundary, Measured}
\label{sec:stratum}

The shape matcher's split of the test set agrees in count with the
organizers' strata. Table~\ref{tab:coverage} gives template-match coverage
per split: every training, practice, and leaderboard case matches a known
shape, as do 580 of the 928 test cases, two for each of the 290 templates, and
the 348 it cannot match equal the count the scorer freezes as the hidden
stratum. Because public data do not identify the private stratum of each test case,
these counts are consistent with the published split without establishing
membership case by case.

\begin{table}[t]
\caption{Template-match coverage by split. The 348 unmatched test cases
equal the scorer's frozen hidden-stratum count.}
\label{tab:coverage}
\centering
\footnotesize
\begin{tabular}{lcccc}
\toprule
split & cases & exact & fuzzy & unmatched \\
\midrule
train & 2,900 & 2,900 & 0 & 0 \\
practice & 290 & 290 & 0 & 0 \\
leaderboard & 580 & 578 & 2 & 0 \\
test & 928 & 578 & 2 & 348 \\
\bottomrule
\end{tabular}
\end{table}

Once the literal words ``true'' and ``false'' are masked
along with the numbers, the 348 unmatched cases are 116 templates
of three draws each. They
are new multi-step scenarios, such as the carbon price at which buying credits
costs the same as abating internally, and none reaches 0.21 shape similarity
to a seen template.

\subsection{Reproducibility}

The ranked archive is a build output rather than an assembled file. One
command in the released code regenerates it from the shipped solver artifacts
and the cup's data and scorer release at dataset version task1-v4
(\url{https://github.com/The-FinAI/IEEE-bigdata-cup}), routing the 348 hidden
cases to the 116 hidden-stratum programs; run from a clean unzip in a fresh
environment, it reproduces the ranked prediction file and archive byte for
byte. A flag makes the same command first rebuild the shape index, solvers and
fallback model from the cup's data, and a from-scratch run of that rebuild on 2~October reproduced every solver
program and, byte for byte, that day's test archive. FinChain is not a build
input: the forms derived from it are written into the solution source. A suite of 489
tests replays every induced component against gold, pins serialisation and
answer policy against the organizers' functions, and validates all three
prediction files with the official tooling. One script recomputes the
coincidence counts of Section~\ref{sec:degeneracy} from the released
5~September builds and the in-sample build's 7~September test archive. The full code,
the hidden-stratum programs included, is shared with these Working Notes at
\url{https://github.com/aditi-p31/finreason-cup-2026} and archived as
doi:10.5281/zenodo.23720135.

\section{What the Boundary Measures}
\label{sec:boundary}

\subsection{Two Strata, Two Capabilities}

The two strata reward different capabilities, and this system's results
separate them. On seen structures the task reduces to recovering a fixed
formula and evaluating it exactly, which is why a pipeline that reuses
programs built once per template matches the labelled practice split and the
gold-withheld leaderboard. On hidden
structures recovery has no instances to work from, so success there requires
reading a novel word problem, binding its quantities, and composing
arithmetic that was never demonstrated, a step taken for the ranked entry
once per template by AI-assisted transcription under the author's review
(Section~\ref{sec:hidden}).

Difficulty does not keep recovery out, but it weakens the gate. Every seen
template validates at every difficulty level, and what an advanced template
adds is depth in the arithmetic, which costs the search more time and a larger
operator pool and is the reason seven finals needed their generator form.
Harder templates also carry relations that the evaluation draws break more
often, and the search selected a coincidence-fitted formula on 4 of 116 basic
templates, 16 of 116 intermediate and 18 of 58 advanced. Structural novelty is
what separates the strata: the hidden stratum contains intermediate and
advanced cases only. A generated
benchmark that wants to resist recovery gains more from new structures than
from harder seen questions.

\subsection{Ranking Arithmetic}
\label{sec:ranking}

Because the combined score is the mean of the strata, a perfect seen score is
worth 0.50 combined, and between entries whose seen scores tie, the hidden
score decides both the combined-score order and the first tiebreaker. The ranked entry answers the hidden stratum with the programs of
Section~\ref{sec:hidden}, and official scoring gives it 1.0000 there and 0.9992 combined, the scores of the three entries above it; the combined step score orders
the four.

\subsection{Routes to the Hidden Stratum}
\label{sec:routes}

Each route we examined for reaching the hidden stratum while keeping a model
out of the prediction path has a precondition that can be checked on each of the
stratum's 348 unlabelled cases. Shape matching reaches none of them
(Table~\ref{tab:coverage}). Reading a generator, the stage-4 route, is not
possible: the published FinChain set holds 290 generator functions, one per
public template. Borrowing the program of the nearest seen template works only
between close neighbours: under leave-one-template-out, none of the 107
intermediate and advanced templates whose nearest same-arity neighbour falls
below 0.30 in shape similarity gets all eleven gold finals from that
neighbour's program, and no unmatched shape reaches 0.21 against any labelled
one. Parsing a stated formula needs one written out, which 46 of the 174
intermediate and advanced practice cases have after an equals sign, against 3
of the 348 hidden cases. The remaining route is the step that stage~5 applies
to seen templates, a program written for each template from its question
text; the ranked entry takes this route (Section~\ref{sec:hidden}). Only that last
route, which needs a calculation stated in words, meets its precondition on
all 348 cases.

\subsection{Implications for Benchmarks and Program Search}

Fresh instances are the usual remedy for contamination
(Section~\ref{sec:related}), and recent
position work argues that released benchmark forms should be
unlearnable~\cite{allawati2026}.
In this cup, which publishes its taxonomy and solved instances, the seen
templates admit closed-form recovery, with each component checked against
every released gold value. Four design consequences follow.
First, a hidden stratum that carries half the primary metric stays out of
recovery's reach, as it did here. Second, averaging a recoverable
stratum equally with one that recovery cannot reach compresses the range where
entries differ, so leading with the per-stratum scores that
the scorer computes would sharpen the comparison. Third, a template-recovery baseline
like ours calibrates the floor: published alongside
model baselines, it would show how much of any score is recovery.
Fourth, make the released draws as generic as the evaluation draws: no
parameter fixed and no pair in a fixed relation unless the question fixes it.
Where the released draws hold a relation the evaluation draws break, as on 101
templates here (on 29 of which the search selected a wrong program), they
pass programs that contradict the stated recipe on the evaluation draws,
and a gate fitted on the labelled draws alone cannot tell such a program from
the right one; agreement with the stated recipe can.

The blind spot is not specific to enumeration. Any method that keeps a
program only because it reproduces solved examples, whether the program is
enumerated, as here and in ARC program search~\cite{icecuber2020}, or written
by a model, has the same blind spot: where every example holds a relation,
agreement cannot separate a program that uses the relation from one that does
not. A leaderboard whose draws behave like the labelled ones separates few
such programs: its draws here
broke the relations on 14 templates, the test draws on 101. What separates
them is a distinguishing input~\cite{jha2010} together with an independent
reference, and in this cup the unlabelled draws and each question's stated
recipe supplied both.

\section{Task~3: Audit Verification by Rule}
\label{sec:task3}

Task~3~\cite{finreason2026task3overview} is ``targeted numeric-fact
verification'': given an excerpt of an SEC XBRL filing, with its instance
document and linkbases, report the value the instance document gives for
a target concept in a stated period and the value that the filing's own
calculation relationships imply. Auditing is one of the four workflows of the
Herculean benchmark~\cite{peng2026herculeanagenticbenchmarkfinancial}, which
finds frontier agents struggling on it. Each case is
built around a finding of one of three XBRL US Data Quality Committee (DQC)
rules: DQC\_US\_0015 (negative values), DQC\_US\_0117 (a dimensional cross
check on statement tables) and DQC\_US\_0126 (a calculation check on
statements without dimensions). Both numbers must match the gold exactly,
under an official language-model judge and a deterministic one applying the
same rubric in code. The 332 practice cases, the FinMR task of
FinAuditing~\cite{10.1145/3805712.3808578}, carry gold and name each
case's rule. The development and test sets, 680 cases each, from filings in no other
set, withhold answers and rule names.

Our entry is a deterministic engine that reads only the case's
query, which carries the filing excerpt, and implements selected mechanisms of the three rules in exact decimal arithmetic, with explicit policies where a rule
leaves a choice open. For DQC\_US\_0126 it adds the target's weighted
calculation children on a statement network without a table and compares the
sum with the reported parent. For DQC\_US\_0117 it adds the members of one of
the rule's checked axes in a statement table and compares them with the
default total (assertion 9574), or
compares a one-member fact with its breakdown on a second axis (assertion
10093). For DQC\_US\_0015 it finds a negative fact of an element the rule lists
as non-negative and reports its magnitude as the implied value. The two relational rules apply to disjoint kinds of
network, which lets the filing's structure decide which one answers, and a
relational finding takes precedence over a negative value. Without a
finding inside the implemented scope, the engine falls back to weaker evidence
in a fixed order. With none, it returns the zero pair the task instructions
prescribe when the filing reports no total for the target in that period, and
otherwise that total and its negation. No practice, development or test case
reaches that last branch. The engine uses no model
and no network, and its only external inputs are the rule sources and
DQC\_US\_0015 element lists of the DQC repository~\cite{dqcrules},
whose per-filing test outputs were never downloaded.

Run on the 1,360 development and test cases in shuffled order under opaque
ids, the engine reproduces every submitted answer, and swapping the practice
rule labels changes no practice prediction, so at run time its answers depend
on neither ids, order nor labels. During the build, the unlabelled development
and test inputs, whose id order tracks the withheld rule, were read, and the
rule scopes were later rewritten from the rule sources with the earlier code
in view; every submitted answer comes from those rewritten scopes. In the
released engine, one command regenerates the final
development and test files byte for byte.

We built the engine on 221 practice cases and held out the other 111,
stratified by rule. The split is by case, and most held-out cases share a
filer with the build set, so the held-out score measures the rule logic on
largely familiar filers. On those cases the engine
scores 53.15\% under the deterministic judge (Table~\ref{tab:task3}), against
6.31\% for the organizers' rule baseline rerun with their kit; on the full
practice set the same rerun reproduces the 7.53\% they publish. Most held-out
misses come from the practice files themselves, which cut the instance
document at 32,768 characters in 185 of the 332 cases, often removing the
target fact: 45 of the 52 held-out misses trace to that cut.
The development and test files show no such cut, and on the 47 held-out cases
with a complete instance document the engine scores 93.62\%. On the
development set its first upload scores 97.06\% under both judges, the figure
on the organizers' board, which ranks by the official judge. Its final version
scores 97.21\% (661 of 680) under the deterministic judge, and the organizers
publish 31.76\% and 33.09\% for their rule baseline there under the
deterministic and official judges.

\begin{table}[t]
\caption{Task~3 accuracy (\%), deterministic judge. Development: the final
version; held-out: 111 practice cases kept out of the build; complete: the 47
of them with an uncut instance document. Baseline: development as published,
practice reruns of the organizers' kit.}
\label{tab:task3}
\centering
\footnotesize
\setlength{\tabcolsep}{4pt}
\begin{tabular}{lccc}
\toprule
entry & development (680) & held-out (111) & complete (47) \\
\midrule
ours & \textbf{97.21} & \textbf{53.15} & \textbf{93.62} \\
rule baseline & 31.76 & 6.31 & 8.51 \\
\bottomrule
\end{tabular}
\end{table}

Three further development uploads, scored by the deterministic judge, tested
one rule-source change and two alternatives the rule leaves open.
Adding assertion 10093 of DQC\_US\_0117 gained one case and changes no
practice prediction. Among several qualifying negative facts, keeping the last
lost two cases and keeping the largest magnitude lost three, so the engine
keeps the fact without dimensions and, failing that, the first in document
order.

Two kinds of miss come from the case data rather than from the rules. Because
DQC\_US\_0015 reports every qualifying negative fact, the one a case keeps is
not recoverable from the filing. The practice set keeps one case per such fact
under an identical question, and four held-out misses are of this kind.
Seventeen groups of byte-identical queries, all with a cut instance
document, carry conflicting gold pairs under DQC\_US\_0015 and
DQC\_US\_0117, so no
deterministic system that reads only the query can match more than 308 of
the 332 practice cases exactly (92.77\%), the most that one answer per
distinct query can match. An excerpt can also omit the target concept, as three held-out
cases with a complete instance do. No held-out or build-set miss comes from
choosing the wrong rule, the wrong axis, a wrong sum or the number format. The final test file, accepted on 3~October, scores 96.62\% under the official
judge and ranks fifth of 23. By rule, the organizers report 464 of 464 test
cases correct for DQC\_US\_0126, all inside its implemented scope, 147 of 162 for DQC\_US\_0015 and 46 of 54 for
DQC\_US\_0117. Under DQC\_US\_0015 the fact a case keeps is the open choice: 22 test answers depend on the fact-selection policy,
more than the 15 misses, and both alternative policies lost on development.
For DQC\_US\_0117 the engine implements both of the rule's assertions; across
all rules, 11 test answers, against 2 on development, come from fallback
evidence outside the implemented scopes, 10 of them a dimensional difference
on a network DQC\_US\_0117 does not check. These are diagnostic groups, not identified errors: with test answers
withheld, which of them account for the 23 misses is unknown.

\section{Related Work}
\label{sec:related}

Degenerate baselines probe what a benchmark measures by denying a system the
capability it claims to test, usually by deleting part of the input.
Hypothesis-only models recover much of the label in natural language
inference~\cite{poliak2018,gururangan2018}, solvers that never see the
question answer a large fraction of math word problems~\cite{patel2021}, and
choices-only models answer multiple-choice questions with the question
removed~\cite{balepur2024}. The regularities those probes find are left by how
the dataset was built and found after the fact, and they are statistical: a
cue correlates with a label. Here a program produced the items: the
regularity is exact, and the degenerate baseline can be that program
recovered in closed form; the probe's output is a component that either
reproduces every gold value it was derived from or does not ship.

Program search fitted to solved examples is established competition practice.
Wind's first-place ARC 2020 entry enumerated programs in a hand-built language
and ranked them by how many of a task's demonstration pairs they
reproduced~\cite{icecuber2020}. A Nemotron challenge entrant reports solving
all 9,500 released training puzzles with no language model in its solvers, by
writing programs that reverse-engineer each puzzle's hidden
rule~\cite{nemotron2026}; NVIDIA's account of the challenge describes entrants
reverse-engineering puzzle families~\cite{nvidia2026}. In both settings the
check on a fitted program is a withheld item of the same task, ARC's test pair
or the puzzle's query. That is the control our held-out rebuild applies, and
here it misses most of its coincidence-fitted components, because the
withheld instance shares the labelled draws' sampler. Semantic parsing knows
the failure as spurious logical forms, consistent with the gold answer for the
wrong reason, and filters them using generated tables whose answers were
crowdsourced~\cite{pasupat2016}. Upadhyay and Chang score algebra solvers on
derivations, which align coefficients with numbers in the text, since a wrong
equation system can still answer correctly~\cite{upadhyay2017}; the cup's
trace-slot gold carries no such alignment, and 46 wrong slot programs
reproduced all eleven of their gold values. Underspecification is the general case:
predictors that perform equally well on held-out data from the training
distribution and behave differently in deployment~\cite{damour2022}. In program
synthesis, a distinguishing input separates two programs that fit the same
examples~\cite{jha2010}; here the unlabelled evaluation questions, which the
search never fitted, serve as such inputs and, with each question's stated
recipe as the reference, expose coincidences on 38 of 290 templates
(Section~\ref{sec:degeneracy}).

On the evaluation-design side, DyVal~\cite{zhu2024dyval},
NPHardEval~\cite{fan2024nphardeval}, functional
benchmarks~\cite{srivastava2024functional} and the contamination
literature~\cite{chen2025survey} converge on one remedy: evaluate on
freshly generated instances. GSM-Symbolic makes the model-side
dual argument, that re-instantiating a template moves model accuracy, so one
fixed instance cannot stand for its template~\cite{mirzadeh2024}.
Seen-versus-held-out procedural splits quantifying memorisation against
generalisation were popularised by procedurally generated RL
environments~\cite{cobbe2019,cobbe2020}, and the cup's seen and
hidden split applies that idea to generated word problems. FinChain~\cite{xie-etal-2026-finchain}
contributed the symbolic taxonomy and the step-level supervision design the
cup builds on.

Our measurement applies to a benchmark that already follows that remedy: the
cup generates fresh instances, yet every seen template admits a closed-form
program that matches all of its labelled draws, because the release exposes
the generating structure even when every instance text is new. The relation
scan adds a second condition the remedy does not state: the released
instances must be generic, holding no exact relation that evaluation draws are
free to break. The effect also runs opposite to contamination: contamination
lifts a score an entrant did not earn, while here the labelled draws pass a
program the stated recipe contradicts.

\section{Threats to Validity}
\label{sec:threats}

Two measurements bear on the seen test stratum: the stated-recipe agreement,
computed on the evaluation draws themselves and covering 578 of the 580 scored
seen cases, and official scoring, whose totals imply 579 of the 580 seen finals correct. The recipe check is an agreement with our reading of the
questions, and organizer scoring gives it an external check: gold agrees with it on the leaderboard draws, which
expose 5 of the 38, and, by the published test totals, on at least 52 of the 53 finals stage~5 changed. Each of the 38 verdicts behind it was worked
from the question text on a draw that exposes the coincidence. Four
unlabelled draws exist per template, so a coincidence that none of them breaks
stays invisible; it also cannot move the score. Transfer to the seen test
cases further rests on their being the same 290 structures under fresh
parameter draws, which the coverage measurement supports. The practice-split
headline is in-sample by construction. On the hidden stratum, where the test split releases no gold, the programs
rest on the review and checks of Section~\ref{sec:hidden}, and the organizers' hidden score (Section~\ref{sec:ranking}) is the only
ground truth there.
Our design observations are measured on one cup. Any benchmark that
publishes solved instances from a parametric generator admits the same
relation scan, at the cost of one pass over its parameter columns.

\section{Conclusion}

An executable-reasoning pipeline that builds one exact program per template
from eleven solved instances and the stated recipes matches every final answer and step of the cup's gold-withheld development
leaderboard, but exact agreement with those instances does not
by itself show that a formula is right. On 101 of the 290 templates the labelled draws share a relation that
evaluation draws break, and on 38 the search selected a formula that
reproduces every labelled instance yet contradicts the recipe the question
states. A held-out rebuild from the same labelled
pool misses 76 of its 86 such components: the withheld draw shares the
sampler. A scan for exact parameter relations locates the risk, and the
stated-recipe check on the unlabelled draws identified the 38. Shape
matching shows where our recovery ends. It assigns a recovered template to as many
test cases as the seen stratum holds and to none of the rest, so the hidden
stratum is where this cup measures reading a new problem and composing its
arithmetic; between recovery entries whose seen scores tie, it decides rank unless their hidden scores also tie.
In Task~3, the published rules' checks, executed in exact decimal arithmetic, score 96.62\% on the test set under the official
judge, and the engine's held-out misses, like recovery's coincidences, trace
to the case data. Official scoring ranks the Task~1 entry fourth of 27 and the Task~3 entry fifth of 23. We offer the seen-stratum programs as a
recovery baseline, and the relation scan and the stratum count as design
data for the next generated benchmark.

\par\penalty-100
\begingroup\dimen0=10\baselineskip\dimen2=\pagegoal\advance\dimen2 by -\pagetotal
\ifdim\dimen0>\dimen2 \ifdim\dimen2>0pt \vfil\fi\break\fi\endgroup
\section*{Acknowledgments}

The author conceived this work, selected the target competition and the
solution approach, directed the implementation, verified all reported
results against the raw data and primary sources, and takes full
responsibility for the content. AI assistance (Claude, Anthropic) was used
to implement the described systems and to draft the manuscript text under
the author's direction.

\balance

\end{document}